\documentclass[lettersize,journal]{IEEEtran}
\usepackage{amsmath,amsfonts}
\usepackage{array}
\usepackage[caption=false,font=normalsize,labelfont=sf,textfont=sf]{subfig}
\usepackage{textcomp}
\usepackage{stfloats}
\usepackage{url}
\usepackage{verbatim}
\usepackage{graphicx}
\usepackage{cite}
\usepackage{booktabs}
\usepackage{amssymb}
\usepackage{bm}
\usepackage[ruled,linesnumbered]{algorithm2e}
\usepackage[colorlinks,linkcolor=blue,anchorcolor=blue,citecolor=blue]{hyperref}
\usepackage{microtype} 
\usepackage{etoolbox} 

\begin{document}
	
\title{Toward Explainable Causal Digital Twins for Task-Oriented RAN Optimization}

\author{Shaowen Xiong,~\IEEEmembership{Graduate Student Member,~IEEE}, Fan~Meng, Zening~Liu, Yongming~Huang,~\IEEEmembership{Fellow,~IEEE}
\thanks{This work was supported in part by the Mobile Information Networks National Science and Technology Major Project under Grant 2025ZD1304500, the National Natural Science Foundation of China under Grant Nos. 62225107, 62201394, the Natural Science Foundation on Frontier Leading Technology Basic Research Project of Jiangsu under Grant BK20222001, and the Fundamental Research Funds for the Central Universities under Grant 2242022k60002. (\textit{Corresponding authors: Yongming Huang; Fan Meng.})}

\thanks{S. Xiong and Y. Huang are with the National Mobile Communications Research Lab, Southeast University, Nanjing 210096, China, and also with the Purple Mountain Laboratories, Nanjing 211111, China. Y. Huang is also with the Peng Cheng Laboratory, Shenzhen 518066, China. (email: \{xiongshaowen, huangym\}@seu.edu.cn). F. Meng and Z. Liu are with the Purple Mountain Laboratories, Nanjing 211111, China. (e-mail: \{mengfan, liuzening\}@pmlabs.com.cn).} 
}

\maketitle
	
	\begin{abstract}
		Digital twins (DTs) enable pre-deployment validation of ubiquitous artificial intelligence in sustainable sixth-generation networks. Radio access network (RAN) DTs capture traffic dynamics, protocol operations, and radio conditions to evaluate resource-management and quality-of-service policies without service disruption. However, task-oriented RAN DTs face a tradeoff between explainability and efficiency: protocol replication is interpretable but costly, while black-box predictors are efficient yet opaque and unreliable under interventions. We present an explainable causal DT framework for task-oriented RAN optimization using dynamic structural causal models. The framework characterizes task-relevant causal pathways from control actions to key performance indicators (KPIs), decomposes the RAN DT into network-element domains coupled through explicit protocol interfaces, and represents local mechanisms as rule-driven, physics-guided, or structure-constrained learned components according to protocol knowledge, physical principles, and empirical evidence. A case study shows that reconstruction accuracy and intervention interpretability capture distinct qualities of RAN DTs: the structured DT improves predictive fidelity, while mechanism-aware specification enables traceable what-if analysis along protocol-consistent KPI pathways.
	\end{abstract}

	\begin{figure*}[t]
		\centering
		\includegraphics[width=1.9\columnwidth,keepaspectratio]{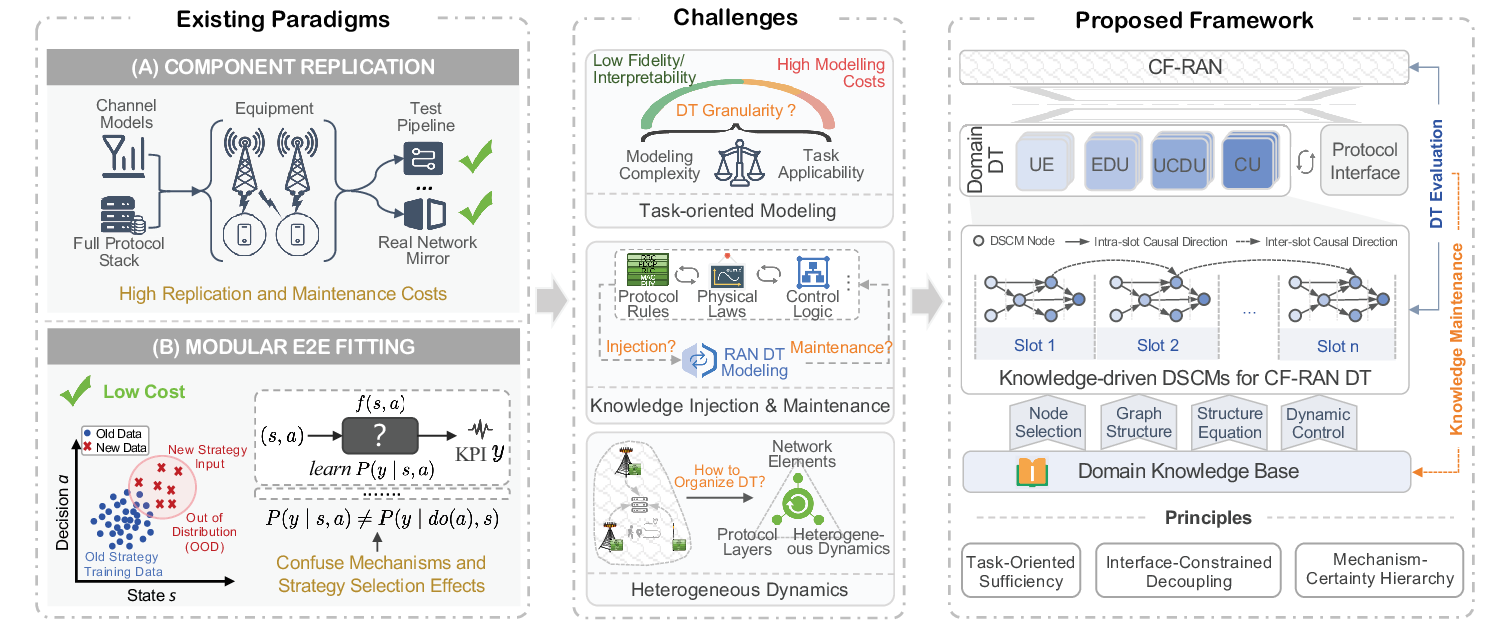}
		\caption{From white-box component replication and black-box prediction to explainable task-oriented RAN DTs.}
		\label{fig:Fig1}
	\end{figure*}
	\section{Introduction}
	As radio access networks (RANs) evolve toward sixth-generation (6G) systems, future networks require highly dynamic, intelligent, and sustainable services beyond connectivity enhancement. Artificial intelligence (AI) enables predictive maintenance, resource allocation, and decision-making, but opaque and data-sensitive black-box models may generalize poorly, limiting reliable validation and explainability in dynamic networks. Therefore, pre-validating AI-driven resource management and quality-of-service optimization policies requires explainable virtual environments, where predicted service changes can be linked to recognizable RAN mechanisms. Recent studies identify network digital twins (NDTs) as virtual replicas that bridge physical networks and AI-driven control~\cite{You2024}, enabling realistic modeling and pre-validation of AI models and candidate policies before deployment.

	Existing RAN DT paradigms mainly follow two routes, namely component-level replication and modular end-to-end (E2E) fitting, as illustrated in the left part of Fig.~\ref{fig:Fig1}. The former preserves protocol-level mechanistic consistency through full-stack emulation \cite{mirzaei2023network, nguyen2024digital}. However, this white-box route often models the network at a granularity finer than required by the target optimization task, resulting in considerable data exchange, computational, and operational overhead, and thereby limiting rapid policy exploration. The latter constructs DTs through E2E statistical learning or advanced AI techniques \cite{gong2023scalable,chai2024generative,xiong2025enhancing}. This black-box route is easier to instantiate for task-specific optimization, but often lacks the transparency required to distinguish statistical correlation, control logic, and physical causation. Consequently, a model may accurately fit historical input-output data while providing limited mechanism-level explanations for intervention- or counterfactual-based what-if analysis. The core challenge is therefore to eliminate unnecessary white-box detail without replacing protocol/physical mechanisms with unconstrained black-box coupling \cite{bariah2024interplay}.
	
	RAN protocols encode rich procedural semantics and well-defined relationships among network entities. Physical-layer processes often follow stable functional forms, whereas cross-layer interactions and feedback loops exhibit structured dependencies across layers and network elements. Learning such domain knowledge entirely through E2E fitting is inefficient, whereas full protocol-stack replication is often unnecessary for task-specific optimization. A task-oriented RAN DT should therefore retain only the mechanisms linking candidate actions to the target key performance indicator (KPI) through state variables, protocol procedures, and physical relations.
 	Since RAN control spans timescales ranging from per-slot link adaptation to slower coordination and traffic evolution, this mechanism chain must remain traceable across multiple timescales. The objective is to expose an explainable, task-relevant action-to-KPI mechanism chain consistent with protocol rules and physical relations, rather than to maximize full-stack fidelity.
	
	These observations motivate three challenges for explainable task-oriented RAN DTs, as illustrated in the center panel of Fig.~\ref{fig:Fig1}. First, how can a DT retain policy-relevant mechanisms while avoiding unnecessary white-box details? Second, how can protocol rules, physical laws, causal priors, and learned modules be systematically combined without making the DT a fragmented hybrid model while retaining domain knowledge? Third, how can heterogeneous dynamics from per-slot link adaptation to network-context evolution be represented in a unified and reusable framework?

	To address these challenges, we introduce a knowledge-driven and structurally decoupled DT framework based on dynamic structural causal models (DSCMs) \cite{Schoelkopfemphetal2021}. The framework learns where mechanisms are incomplete and preserves those already specified. In summary, we provide three design principles for explainable causal RAN DT construction.

	$\bullet$ \textbf{Action-to-KPI causal scoping:} We formulate task-oriented RAN twinning as intervention-aware functional modeling between white-box replication and black-box fitting. Guided by task-oriented sufficiency, twinning variables are selected for action-to-KPI propagation, covering control, mediation, context, and interface factors required for policy reasoning.

	$\bullet$ \textbf{Interface-constrained structural decoupling:} We define protocol interfaces as causal boundaries for composing domain DTs, allowing cross-domain dependencies only through protocol-consistent information, control commands, feedback signals, or physical relations. This preserves traceable explanation pathways and reduces correlation-driven coupling.

	$\bullet$ \textbf{Mechanism-aware local model specification:} We specify local structural equations using protocol knowledge, physical laws, and empirical data as rule/physics-guided, or structure-constrained mechanisms. This hybrid assignment preserves known mechanisms, calibrates partially known relations, and learns uncertain local behaviors under structural constraints.
	
	Together, these insights make the proposed RAN DT explainable by ensuring that its variables, protocol interfaces, and local mechanisms enable tracing policy evaluations and what-if responses through recognizable RAN operations. Within the functional-modeling layer of general-purpose NDT reference architectures \cite{nguyen2024digital}, the framework defines how a RAN DT instance is scoped, coupled, and locally modeled using hybrid modeling, physics-informed learning, and causal reasoning under protocol-defined structures. Cell-free RAN (CF-RAN) \cite{wang2023full} is adopted as an example due to its distributed coordination, strong coupling, and multi-timescale control, while the methodology remains applicable to other RAN architectures.

	The remainder of this article is organized as follows. Section \ref{section:2} defines the DT modeling scope and representation. Section \ref{section:3} presents domain-knowledge-guided construction of DSCM-based domain DTs. Section \ref{section:4} discusses evaluation and knowledge maintenance. Section \ref{section:6} provides a system-level case study, and Section \ref{section:7} concludes with future opportunities.

	\section{Explainable Modeling Scope and Unified Representation} \label{section:2}
	This section first defines the modeling scope of the CF-RAN DT and explains why its construction requires both a DSCM-based formulation and domain knowledge. The proposed DT is neither a full white-box replica nor a black-box predictor, but is scoped by the mechanisms needed to explain how candidate actions affect task KPIs.
	
	\subsection{Task-Oriented Modeling Scope}
	For optimization, a task-oriented CF-RAN DT should retain only task-sufficient variables and mechanisms that explain how candidate control actions affect the target KPI. Causal scoping identifies the variables, mechanisms, and boundary inputs required to model control effects on a target KPI under specified conditions and over a defined horizon.
	
	In CF-RAN, this principle leads to four types of domain DTs aligned with network functions and interfaces, including $N$ user equipments (UEs), $M$ edge distributed units (EDUs), $K$ user-centric distributed units (UCDUs), and a cloud-centric unit (Cloud-CU), as shown in the right part of Fig.~\ref{fig:Fig1}. The UE DT captures user behavior and traffic arrivals, the EDU DT models physical-layer transmission and local channel observations, the UCDU DT supports centralized scheduling and inter-EDU coordination, and the Cloud-CU DT aggregates low-layer context for longer-timescale management and orchestration. Each UE may connect to multiple EDUs but only one UCDU.
	
	Variables within each CF-RAN domain DT describe local state evolution and control effects, whereas cross-domain variables capture information exchanged through explicit interfaces. This motivates a task-oriented sufficiency principle, under which a task-oriented RAN DT retains variables that act as candidate controls, mediate action effects, determine the target KPI through protocol-defined or physically meaningful pathways, shape action-response relations, or transmit cross-domain information. Variables that do not support intervention reasoning for the target task can be omitted.

	\subsection{Unified Representation for the CF-RAN DT}
	For wireless optimization, the CF-RAN DT should capture intra-domain state evolution, control effects, and noisy cross-domain information propagation. A scoped CF-RAN DT can therefore be modeled as a dynamic causal system, for which the DSCM provides a unified representation. Formally, each domain DT is defined as $\mathcal{M}=\left(\mathcal{V},\mathcal{E},\mathcal{F},\mathcal{U},\mathcal{T},\mathcal{I}\right)$, where $\mathcal{V}$ contains task-relevant variables, $\mathcal{E}$ represents causal or procedural dependencies, $\mathcal{F}$ specifies structural equations, $\mathcal{U}$ captures exogenous disturbances, $\mathcal{T}$ defines update clocks and temporal lags, and $\mathcal{I}$ denotes explicit RAN interfaces with other domains. This representation makes the modeling scope explicit: $\mathcal{V}$ records what is twinned, $\mathcal{E}$ and $\mathcal{I}$ define how mechanism effects propagate, $\mathcal{F}$ specifies local mechanisms, and $\mathcal{T}$ determines when effects appear. A complete task-oriented RAN DT is then constructed by composing multiple domain DTs through their interface variables.
	
	This DSCM formalism separates four modeling choices that are often obscured in black-box twins: which variables are retained, how they are connected, how each mechanism is computed, and how states evolve. However, the formalism alone does not determine these choices, since they should be informed by domain knowledge. Accordingly, the proposed RAN DT is not a loose combination of AI predictors and simulators. It is a domain knowledge-driven DSCM in which protocol rules, physical laws, and causal priors are embedded during construction, so that later policy tests remain tied to recognizable network mechanisms.

\begin{figure*}[t]
	\centering
	\includegraphics[width=1.98\columnwidth,keepaspectratio]{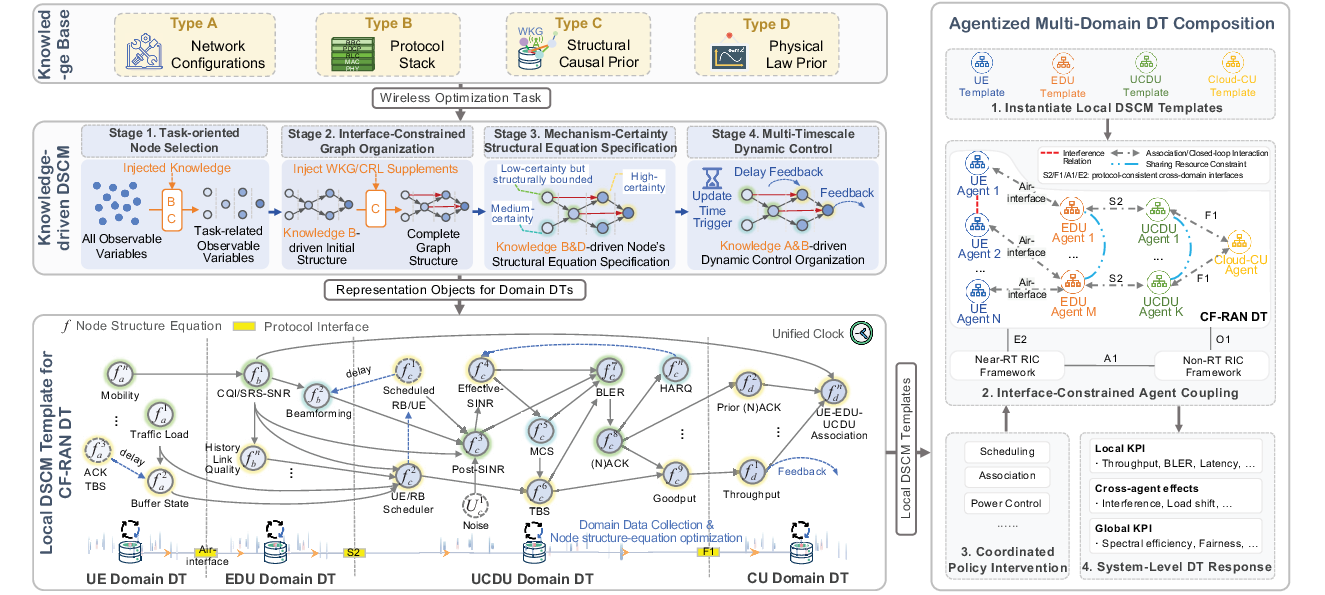}
	\caption{Explainable task-oriented DSCM construction with interface-constrained explanation pathways for CF-RAN DT.}
	\label{fig:Fig2}
\end{figure*}
	
	\section{Explainable Task-oriented RAN DT} \label{section:3}
	The construction of a CF-RAN DT starts from a wireless optimization task and available RAN knowledge. As shown in Fig.~\ref{fig:Fig2}, the proposed method identifies a task-sufficient modeling scope, organizes retained variables into domain DSCMs, and restricts cross-domain links to protocol-consistent interfaces. Local mechanisms are specified according to protocol knowledge, physical relations, and empirical data support, using deterministic rules, physics-guided relations, or structure-constrained learned modules only where knowledge is incomplete. Multi-timescale dynamic control governs mechanism updates and delayed feedback propagation. The resulting domain DT provides an explainable and interface-traceable functional model for task-oriented policy evaluation.

	\subsection{Representation Objects of the Domain DT}
	
	Each domain DT contains four representation objects. The first is a set of nodes, including state variables, control variables, interface variables, and contextual variables. The second is a directed graph that describes causal and procedural dependencies. The third is a set of local structural mechanisms that generate node values from their parents and disturbances. The fourth is a dynamic-control rule that defines when and how node states are updated. Together, these objects allow the DT to describe not only KPI values, but also the mechanism through which a control action changes the network state.
	
	The representation is modular, allowing rule-based equations to evolve with protocols, learned modules to be recalibrated under environmental drift, and verified nodes to be reused across tasks. This design makes the DT lightweight, maintainable, and accountable. The four stages for constructing a domain DT are described below.
	
	\subsection{Task-Oriented Node Selection}
	Node selection follows the task-specific action-to-KPI pathway suggested by protocol procedures, physical relations, and available observations. Given a specific task, the domain DT should retain the state, control, and contextual variables that are essential for control generation, KPI evolution, and cross-domain information propagation. Rather than relying solely on statistical associations, node selection should be guided by domain knowledge, including protocol procedures and wireless knowledge graphs (WKGs) \cite{huang2024learning}.
	
	The node set is then organized according to network-element domains, the propagation pathways of control loops, and protocol interfaces. Intra-domain nodes characterize local state evolution and control effects, while cross-domain nodes represent information exchanged between domains, such as link feedback, scheduling decisions, and association information. In this way, node selection avoids both over-replication, where every protocol detail is retained, and under-modeling, where variables critical to policy response are removed.
	
	Task-oriented node selection implements causal scoping at the variable level. Nodes are retained for their roles in representing candidate controls, mediating their effects on the KPI, or supplying the required context and boundary information. Their observability or representation through proxies is then assessed to support modeling. Thus, inclusion is guided by a variable’s role in the modeled response, rather than solely by its predictive contribution.

	\subsection{Knowledge-driven Causal-Graph Organization} 

The causal-graph structure should not be learned through unconstrained global search, since protocol procedures, system logic, and physical relationships already define many dependencies in RANs. This structure specifies which states influence scheduling decisions, which control actions alter link behavior, and which information can be exchanged across network-element domains through interfaces. For example, link quality influences modulation and coding scheme (MCS) selection, MCS and allocated resources determine transport block size (TBS), and TBS, channel state, and link reliability jointly affect goodput. These known relations form the DSCM backbone and reduce the search space for data-driven causal discovery.

	For relations that are only partially known, WKGs \cite{huang2024learning} and causal representation learning (CRL) \cite{Schoelkopfemphetal2021} can be used to suggest or refine local uncertain dependencies under protocol and validation constraints. The purpose is to use data where the knowledge base is incomplete, rather than to rediscover the entire causal system from scratch. A distinctive feature of the proposed framework is interface-constrained cross-domain dependency. A dependency between domain DTs is introduced when information, control commands, or feedback signals are supported by explicit RAN interfaces or physical relations. This avoids a dense correlation-driven causal graph and keeps cross-domain pathways tied to recognizable RAN operations.
	
	Compared with a generic causal abstraction, the proposed causal graph treats protocol interfaces as both structural and explanatory boundaries. The introduced cross-domain causal edges make each intervention pathway traceable to a meaningful RAN operation and reduce the risk of introducing edges that are only supported by historical correlation. These explicit boundaries also support local mechanism reuse and help distinguish the scaling contributions of replicated mechanisms and cross-domain dependencies.

	\subsection{Knowledge-driven Structural Equation Specification}
	
	Structural equations define node-level mechanisms and are specified according to a mechanism-certainty hierarchy, where certainty reflects support from protocol specifications, physical relations, and empirical data. Rather than merely combining rule-driven, physics-guided, and learned equations, the domain DSCM assigns them according to task role, interface position, and available evidence. High-, medium-, and low-certainty mechanisms are modeled respectively as rule-driven, physics-guided, and structure-constrained learned equations. For a node $v\in\mathcal{V}$, at the time index $t$, the structural equation is written as $f\left(\mathrm{Pa}(v,t),u(t),\theta\right)$, where $\mathrm{Pa}(v,t)$ denotes the parent variables, $u(t)$ represents exogenous disturbances, and $\theta$ contains calibratable parameters when needed.

	$\bullet$ \textbf{High-certainty mechanisms} use rule-driven equations when the mechanism is explicitly specified by protocol rules or system logic. TBS is a typical example. Its value follows a constrained mapping from MCS, resource allocation, and other related transmission parameters. (N)ACK follows a specified stochastic rule conditioned on the estimated BLER. Known rules need not be relearned from partial data.

	$\bullet$ \textbf{Medium-certainty mechanisms} use physics/process-guided structural equations when the functional form is stable, but parameters vary across environments. Examples include path loss modeling, outer loop link adaptation (OLLA)-based MCS selection, throughput-resource occupancy relations, hybrid automatic repeat request (HARQ), and queueing dynamics. These mechanisms should be locally calibrated rather than replaced by unconstrained learning \cite{Wang2025a, ma2025bridging}.
	
	$\bullet$ \textbf{Low-certainty but structurally bounded mechanisms} are modeled using learned equations when explicit forms are difficult to specify but input dependencies and output boundaries are well defined. Structural constraints may, for example, encode temporal dependencies in CQI prediction, user-pairing structure in post-signal-to-interference-plus-noise ratio (SINR) interference modeling, and a nonincreasing block error rate (BLER) response to SINR for fixed MCS and TBS, with further adaptation enabled by domain generalization methods \cite{Wang2025,XiongTMC2026,Li2026}.

	In this way, data are primarily used for parameter learning, local mechanism approximation, and environmental adaptation, instead of inferring every functional relation from scratch.

	\subsection{Knowledge-driven Dynamic Control}
	RAN mechanisms evolve at different timescales. Some physical-layer variables update every slot, HARQ and link adaptation depend on recent history, and configuration or mobility context changes more slowly. The proposed framework uses a unified slot-based timeline as the alignment basis. Fast-varying variables may be updated per slot, finite-memory variables are represented by recursive or lagged nodes, and slow context variables are updated at their configured periods. This keeps the timing model simple while preserving the multi-timescale nature of the real network.
	
	This is important for intervention analysis. An intervention $do(a_t=\bar{a})$ changes the selected control variable at its decision time granularity, but its effect may reach different nodes with different delays. For example, a scheduling intervention can immediately change physical resource block (PRB) allocation, affect TBS in the same or next slot, and influence reliability statistics only after aggregation over a feedback window.

\begin{table*}[t]
		\centering
		\setlength{\tabcolsep}{3pt}
		\caption{Design guidelines for constructing explainable task-oriented RAN DTs}
		\scalebox{0.88}{\begin{tabular}{p{0.11\textwidth}p{0.21\textwidth}p{0.32\textwidth}p{0.44\textwidth}}
			\toprule
			\textbf{Step} & \textbf{Knowledge source} & \textbf{Design principles} & \textbf{RAN example} \\
			\midrule
			Variable scoping &
			Task objective, observable variables, and protocol procedures &
			Retain actions, mediators, contexts, and interface variables that support action-to-KPI reasoning &
			\textit{UE:} mobility, traffic, etc.; \textit{EDU:} CQI, etc.; \textit{UCDU:} UE-PRB, MCS, TBS, SINR, BLER, (N)ACK, goodput, etc.; \textit{CU:} prior (N)ACK, etc.;  \\
			
			Causal graph organization &
			RAN procedures/interfaces, physical relations, and signaling flows &
			Retain dependencies of protocol-consistent information/control/feedback exchange or physical relation &
			UE-PRB/CQI$\rightarrow$SINR, lagged (N)ACK/SINR$\rightarrow$ MCS, MCS/PRB $\rightarrow$ TBS, MCS/TBS/SINR$\rightarrow$BLER$\rightarrow$(N)ACK, TBS/(N)ACK$\rightarrow$goodput. \\
			
			Local mechanism specification &
			Protocol standards, physical laws, and empirical data &
			Design evidence-based rule/physics-guided, or structure-constrained mechanisms &
			\textit{High certainty}: UE-PRB pairing, TBS, (N)ACK, goodput, etc.; \textit{Medium certainty}: MCS, HARQ, etc.; \textit{Low certainty}: CQI, SINR, BLER, etc. \\
			
			Dynamic control &
			Protocol timing, scheduler period, feedback delays, and triggers &
			Assign slot updates, lagged states, aggregation windows, or event triggers &
			Slot-level scheduling, report period, delayed ACK/BLER update \\
			\bottomrule
		\end{tabular}}
		\label{tab:operational_criterion}
	\end{table*}
	
	\subsection{Design Guidelines and Agentized DT Composition}
	
	Table \ref{tab:operational_criterion} summarizes the task-oriented RAN DT construction guidelines in Fig.~\ref{fig:Fig2} by specifying the knowledge source, design principles, and modeling examples. These decisions turn the proposed DSCM construction process into an operational procedure that can be checked during model construction.
	
	After local DSCM templates are constructed, they are instantiated as domain DT agents for UE, EDU, UCDU, and Cloud-CU functions. Each agent maintains a local task-oriented model for its domain, while exchanging only interface-supported information, control commands, and feedback signals with other agents. The cross-agent dependencies are therefore introduced through association relations, interference links, shared resource constraints, and control-loop interactions rather than through unconstrained global coupling.
	
	This yields an agentized CF-RAN DT that preserves reusable local mechanisms and supports coordinated policy intervention and system-level what-if analysis, as illustrated in the right part of Fig.~\ref{fig:Fig2}. Each fixed local DSCM template contributes its internal causal edge count times its instance count, with proportional evaluation costs for fixed input sizes and settings. In particular, full EDU--UE connectivity induces $2MN$ user-specific EDU--UE and EDU--UCDU connections, with proportional causal edge counts and evaluation costs for fixed dependencies and processing costs per connection type. Coupled-input processing and domain coordination add costs depending on the retained interactions and their evaluation requirements.

	\section{Explainability-Oriented Evaluation and Knowledge Maintenance} \label{section:4}
	A DT may reproduce historical KPI in value or distribution while still failing under a new policy or context. The proposed explainable causal DT should therefore be evaluated by whether its selected mechanisms are accurate enough, interpretable enough, and reliable under interventions. Fig.~\ref{fig:Fig3} summarizes DT evaluation criteria and the associated maintenance loop.

	\subsection{DT Evaluation Criteria} \label{section:4-1}
	
	\textit{Outcome consistency} measures predictive fidelity by checking whether the DT reproduces target KPI values or distributions under given conditions. It is necessary for calibration but insufficient for intervention analysis. \textit{Process consistency} measures whether the preserved mechanisms remain reasonable by checking internal state evolution against protocol logic and physical constraints. For example, the throughput gain prediction should not violate link reliability behavior. \textit{Intervention consistency} measures whether the hybrid DT can support policy testing by producing plausible action-to-KPI responses under control perturbations. Together, these criteria evaluate whether protocol-specified, physics-guided, and learned components are coordinated for task-oriented policy evaluation.
	
	A practical validation workflow can proceed in three stages. Outcome consistency is first tested on held-out data to identify major calibration errors. Process consistency is then examined through intermediate variables, such as MCS, TBS, BLER, queue states, and interface messages, under representative conditions. Intervention consistency is finally evaluated by perturbing selected controls and checking whether the responses align with known protocol and physical behavior. A DT validated only by outcomes remains a predictive model rather than an explainable twin for policy testing.

	\subsection{Cross-Task Mechanism Reuse}
	Different RAN optimization tasks often share underlying mechanisms, including channel evolution, HARQ state transitions, link adaptation, and interface propagation. Rebuilding a DT from scratch for each task is costly and may lead to inconsistent representations of the same network behavior. Once a mechanism model has passed outcome, process, and intervention consistency checks, it can be reused in related tasks with only local calibration. This mechanism-level reuse is a key benefit of a structurally decoupled DT, going beyond reuse at the dataset or model-weight level.
	
	\subsection{Domain Knowledge Maintenance}
	As wireless networks evolve, the knowledge embedded in a DT should be maintained through observable operational changes rather than periodic manual inspection alone. Persistent residual drift may indicate that a calibrated physical mechanism or learned module no longer matches the current environment. Changes in protocol versions, configuration settings, or interface messages may invalidate existing rules or disrupt cross-domain information flow. Similarly, if a causal dependency becomes unstable or a previously negligible variable affects the target KPI under a new context, the corresponding graph structure should be revisited.

\begin{figure*}[t]
	\centering
	\includegraphics[width=1.98 \columnwidth,keepaspectratio]{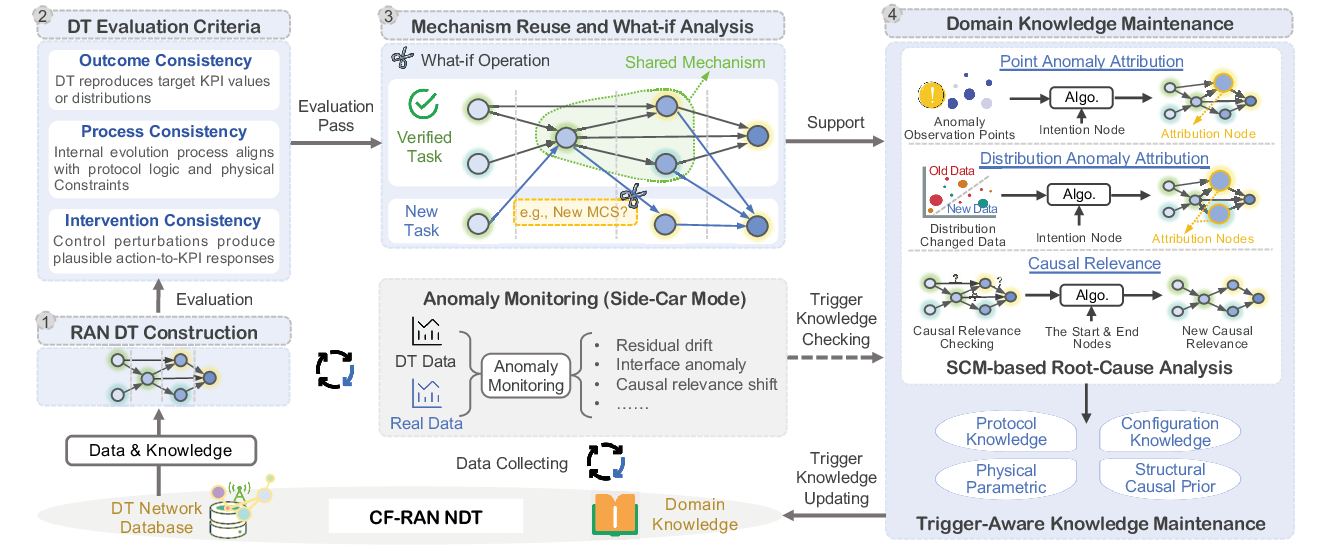}
	\caption{Explainability-oriented RAN DT validation and domain knowledge maintenance loop.}
	\label{fig:Fig3}
\end{figure*}

Such updates should remain localized whenever possible. As illustrated in Fig.~\ref{fig:Fig3}, side-car monitoring compares DT outputs with real-network observations and triggers SCM-based root-cause analysis. Point-anomaly and distribution-anomaly attribution can trace observed deviations to candidate mechanisms, while causal-relevance checks examine whether the retained dependencies remain appropriate. These findings guide updates to protocol and configuration knowledge, physical parameters, or structural causal priors, followed by corresponding local recalibration, retraining, or structural revision. The updated knowledge feeds back into DT construction, and the affected mechanisms and their downstream responses are reassessed using the consistency criteria in Section \ref{section:4-1}. Continued monitoring then checks whether discrepancies persist or recur.

	\section{A Case Study} \label{section:6}
	We evaluate the framework through system-level simulations of multi-user pairing and link reliability, focusing on whether the DT produces intervention responses consistent with the causal mechanisms along the action-to-KPI path.

	\subsection{Experimental Setup}
	We implement a downlink system-level simulator with an EDU, a UCDU, a CU, and custom UE–PRB pairing and MCS control on an Intel Core i7-13700 workstation. Six full-buffer users move randomly in the coverage area, while the slot-level CQI, UE–PRB pairing, MCS, post-SINR, TBS, ACK, BLER, and goodput are recorded and treated as twinning objects. We collect $5,000$ time slots and compare three twinning methods. E2E-GNN predicts the key twin variables directly from observed inputs without explicit knowledge constraints. DSCM specifies the domain DT objects, preserves high-certainty mechanisms, and learns uncertain ones, as detailed in Fig. \ref{fig:Fig2} and the ``RAN example'' of Table \ref{tab:operational_criterion}. To assess the benefits of mechanism-aware specification, DSCM (All-MLP) retains the same causal graph and parent sets as DSCM but sets MCS, SINR, TBS, and BLER mechanisms as multilayer perceptron (MLP) networks. Together, the three-model comparison helps distinguish the role of explicit task-oriented structure from that of local mechanism specification. The time series is split into $50\%$ training, $15\%$ validation, and $35\%$ testing samples, and each what-if point is evaluated over $1000$ samples.

	\subsection{Evaluation Results}
	
	The main observation is that reconstruction accuracy and intervention interpretability measure different qualities of an RAN DT. On testing samples, DSCM (All-MLP) gives the strongest outcome consistency, with a goodput MAE of $83.71$ bits, a SINR MAE of $0.424$ dB, and an ACK accuracy of $94.68\%$. DSCM has a higher goodput MAE of $97.62$ bits, but it keeps the protocol TBS equation exact, namely zero TBS error. E2E-GNN has larger errors on both TBS and goodput, with MAEs of $125.73$ bits and $151.35$ bits. These results suggest that predictive fidelity benefits from task-oriented structure in the task-relevant mechanism path. In $100$ repeats, DSCM, E2E-GNN, and the full-stack simulator require mean execution times of 3.81, 2.46, and 9340 ms per closed-loop evaluation, respectively, with corresponding mean memory usage of 0.29, 0.22, and 0.9 GB.
	
\begin{figure}[t]
	\centering
	\includegraphics[width=1.0 \columnwidth,keepaspectratio]{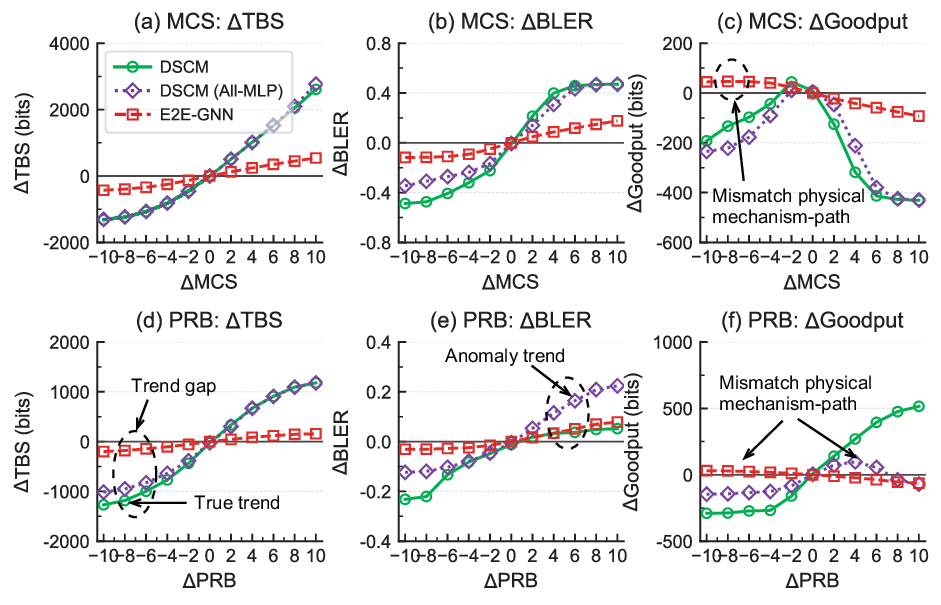}
	\caption{Mechanism consistency of TBS, BLER, and goodput responses under MCS and PRB what-if analysis.}
	\label{fig:fig2_mechanism_sanity}
\end{figure}

	Fig.~\ref{fig:fig2_mechanism_sanity} evaluates whether the fitted twins explain control effects through a coherent TBS-BLER-goodput path. The DSCM response follows the expected mechanism. Raising MCS increases TBS, but it also increases BLER, so the useful goodput eventually drops when reliability becomes the limiting factor. At $\Delta\mathrm{MCS}=10$, TBS increases by about $2608$ bits while BLER rises by $0.471$, leading to a goodput decrease of about $431$ bits. In contrast, adding PRBs mainly enlarges TBS with only a moderate BLER penalty. At $\Delta\mathrm{PRB}=10$, DSCM increases TBS by about $1180$ bits and goodput by about $516$ bits. DSCM (All-MLP) fits the observations better, yet its PRB intervention assigns a much stronger BLER penalty. At $\Delta\mathrm{PRB}=10$, it predicts almost the same TBS increase as DSCM, about $1177$ bits, but BLER rises by $0.224$, and $\Delta$Goodput becomes negative. E2E-GNN shows a different limitation. Its effects are strongly compressed, and the same PRB intervention gives only about $158$ bits of TBS increase with a negative goodput response. Under these interventions, especially in the PRB scenario, E2E-GNN and DSCM (All-MLP) exhibit mechanism-inconsistent responses, whereas DSCM better preserves the expected action-to-KPI mechanism path.
	
	Overall, it follows that RAN DTs should be evaluated beyond point prediction by assessing whether their what-if responses remain consistent with RAN mechanisms. Task-oriented structure improves observational reconstruction, while mechanism-aware specification enhances intervention interpretability.
	
	\section{Conclusion and Future Opportunities} \label{section:7}

	This article argues that task-oriented RAN DTs should be explainable by design rather than full-stack protocol replicas or black-box predictors. The proposed framework focuses DTs on task-relevant action-to-KPI pathways, couples domain DTs through protocol-consistent interfaces, and models local mechanisms using protocol, physical, and data evidence. The case study implies that prediction accuracy and intervention interpretability represent distinct DT qualities, where the structured DT improves prediction and mechanism-aware specification aligns what-if responses with recognizable wireless processes. Future research opportunities are as follows.

	$\bullet$ \textbf{Auditable Knowledge Governance:}
	As protocols, traffic, and deployment contexts evolve, future RAN DTs should move beyond periodic retraining toward auditable knowledge-object governance. When drift, protocol changes, or interface anomalies occur, the DT should localize the affected parameter, relationship, rule, timing relation, or mechanism, and support traceable updates and rollback.

	$\bullet$ \textbf{Intervention Validity under Partial Observability:}
	Practical RAN logs are often incomplete, delayed, and policy-dependent, which may bias what-if evaluation. Within the proposed framework, missing inputs could be estimated from historical data and related observations, while unobserved variables could be modeled as latent factors linked to observed quantities. Such extensions require uncertainty propagation through the action-to-KPI path and additional assumptions or measurements to address confounding when unobserved factors affect both control actions and outcomes.

	$\bullet$ \textbf{Scalable Validation for Hybrid DTs:}
	As RAN DTs combine rule-driven, physics-guided, and learned mechanisms across multiple controllers and network entities, validation should extend beyond single-output predictive accuracy. Future methods need to test whether concurrent interventions produce stable, physically plausible, and interface-consistent responses across coupled DT domains.

\bibliographystyle{IEEEtran}
\bibliography{reference}

\begingroup
\patchcmd{\IEEEbiographynophoto}
  {\vskip 4\baselineskip plus 1fil minus 0\baselineskip}
  {\vskip 1\baselineskip}
  {}
  {\PackageError{biography-spacing}{Cannot patch IEEEbiographynophoto}
    {Check the biography spacing definition in IEEEtran.cls.}}

\begin{IEEEbiographynophoto}{Shaowen Xiong} (Graduate Student Member, IEEE) is currently pursuing the Ph.D. degree in the information and communication engineering from Southeast University, Nanjing, China. His current research interests include intelligent wireless communication and network digital twin.\end{IEEEbiographynophoto}
\begin{IEEEbiographynophoto}{Fan Meng} is now an Associate Research fellow at Purple Mountain Laboratories, focuses on the integration of AI and RAN, encompassing both theoretical studies and experimental verification.\end{IEEEbiographynophoto}
\begin{IEEEbiographynophoto}{Zening Liu} is currently a Researcher with the Purple Mountain Laboratories, Nanjing, China. His current research interests include B5G/6G network intelligence and deterministic wireless communication.\end{IEEEbiographynophoto}
\begin{IEEEbiographynophoto}{Yongming Huang} (Fellow, IEEE) is a Full Professor with the National Mobile Communications Research Laboratory, Southeast University, Nanjing, China. He also serves as the Director of the Pervasive Communication Research Center, Purple Mountain Laboratories, Nanjing, China. His current research interests include intelligent 5G/6G mobile communications and mmWave wireless communications.\end{IEEEbiographynophoto}
\par\vfill 
\endgroup
	
\end{document}